%% file: main.tex
\documentclass[sigplan,screen]{acmart}
\acmConference[TPSA 2027]{Theory and Practice of Static Analysis}{January 12, 2027}{Mexico City, Mexico}
\acmYear{2027}
\acmDOI{}
\acmISBN{}
\usepackage{graphicx}
\usepackage{xcolor}
\newcommand{\revision}[1]{#1}
\title[ConstraintFlow: Specifying, Verifying, and Executing DNN Certifiers]{ConstraintFlow: Specifying, Verifying, and Executing DNN Certifiers}

\author{Avaljot Singh}
\email{avaljot2@illinois.edu}
\affiliation{%
  \institution{University of Illinois Urbana-Champaign}
  \country{USA}
}

\author{Yasmin Chandini Sarita}
\affiliation{%
  \institution{University of Illinois Urbana-Champaign}
  \country{USA}
}
\email{ysarita2@illinois.edu}

\author{Qiuhan Gu}
\affiliation{%
  \institution{University of Illinois Urbana-Champaign}
  \country{USA}
}
\email{qiuhang2@illinois.edu}

\author{Dushyant Bharadwaj}
\affiliation{%
  \institution{University of Illinois Urbana-Champaign}
  \country{USA}
}
\email{db50@illinois.edu}

\author{Heng Zhong}
\affiliation{%
  \institution{University of Illinois Urbana-Champaign}
  \country{USA}
}
\email{hengz2@illinois.edu}

\author{Aditya Mishra}
\affiliation{%
  \institution{University of Illinois Urbana-Champaign}
  \country{USA}
}
\email{mishra27@illinois.edu}

\author{Charith Mendis}
\affiliation{%
  \institution{University of Illinois Urbana-Champaign}
  \country{USA}
}
\email{charithm@illinois.edu}
\author{Gagandeep Singh}
\affiliation{%
  \institution{University of Illinois Urbana-Champaign}
  \country{USA}
}
\email{ggnds@illinois.edu}

\begin{document}
\begin{abstract}
Developing an abstract interpretation-based DNN certifier requires
mathematical analysis design, soundness reasoning, and efficient
implementation. We present ConstraintFlow, a programming languages
framework in which a common mathematical specification supports
soundness verification, tensor compilation, structured sparsity,
architecture specialization, and transformer synthesis. Formal results
connect verification and execution to the specification under stated
assumptions. ConstraintFlow supports a variety of DNN certifiers with
different abstract domains and propagation strategies. We specify four
existing certifiers and four new certifiers, each in just 11--67 lines of
code. We automatically compile these specifications into optimized
tensor-level code. The generated programs achieve a
$7.1\times$ geometric-mean GPU runtime speedup over
auto\_LiRPA, a state-of-the-art hand-optimized library, for DeepPoly,
a~widely~used~DNN~certifier.
The code is available at
\url{https://github.com/uiuc-focal-lab/constraintflow/tree/main}.
\end{abstract}
\maketitle
\input{workshop-body}
\clearpage
\balance
\bibliographystyle{ACM-Reference-Format}
\bibliography{main}
\end{document}

%% file: workshop-body.tex
\section{Introduction}
\revision{Deep Neural Networks (DNNs) are increasingly deployed in diverse
applications, including safety-critical domains such as
healthcare~\cite{medicaldnn} and autonomous driving~\cite{driving}.
Therefore, ensuring these models behave reliably under adversarial or
unexpected inputs has become a key challenge. Abstract
interpretation~\cite{cousot1977} has emerged as one of the most practical
and scalable approaches to DNN formal certification~\cite{ai2,deeppoly,gpupoly}.
Rather than enumerating inputs, an abstract interpretation-based
certifier propagates overapproximations of sets of values through the
DNN layer by layer. If the resulting overapproximation at the output
satisfies the property, certification succeeds with a guarantee that
covers every input in the region simultaneously. This approach certifies
DNN properties with guarantees that testing cannot provide.}

\revision{Building a new abstract interpretation-based DNN certifier,
however, requires simultaneous expertise in formal methods, DNN
architectures, and tensor programming. A framework for developing these
certifiers must address four challenges. \emph{Generality} requires
supporting different abstract domains, transformers, and propagation
strategies. These choices trade off precision and scalability
differently, and no single design works best for every network and
property. \emph{Verifiability} requires establishing the soundness of the
certifier itself. Each new or modified transformer must over-approximate
the network operation it models, a property typically established
through manual mathematical proofs.}

\begin{figure*}[!t]
  \centering
  \includegraphics[width=0.87\textwidth,trim={20bp 90bp 20bp 90bp},clip]{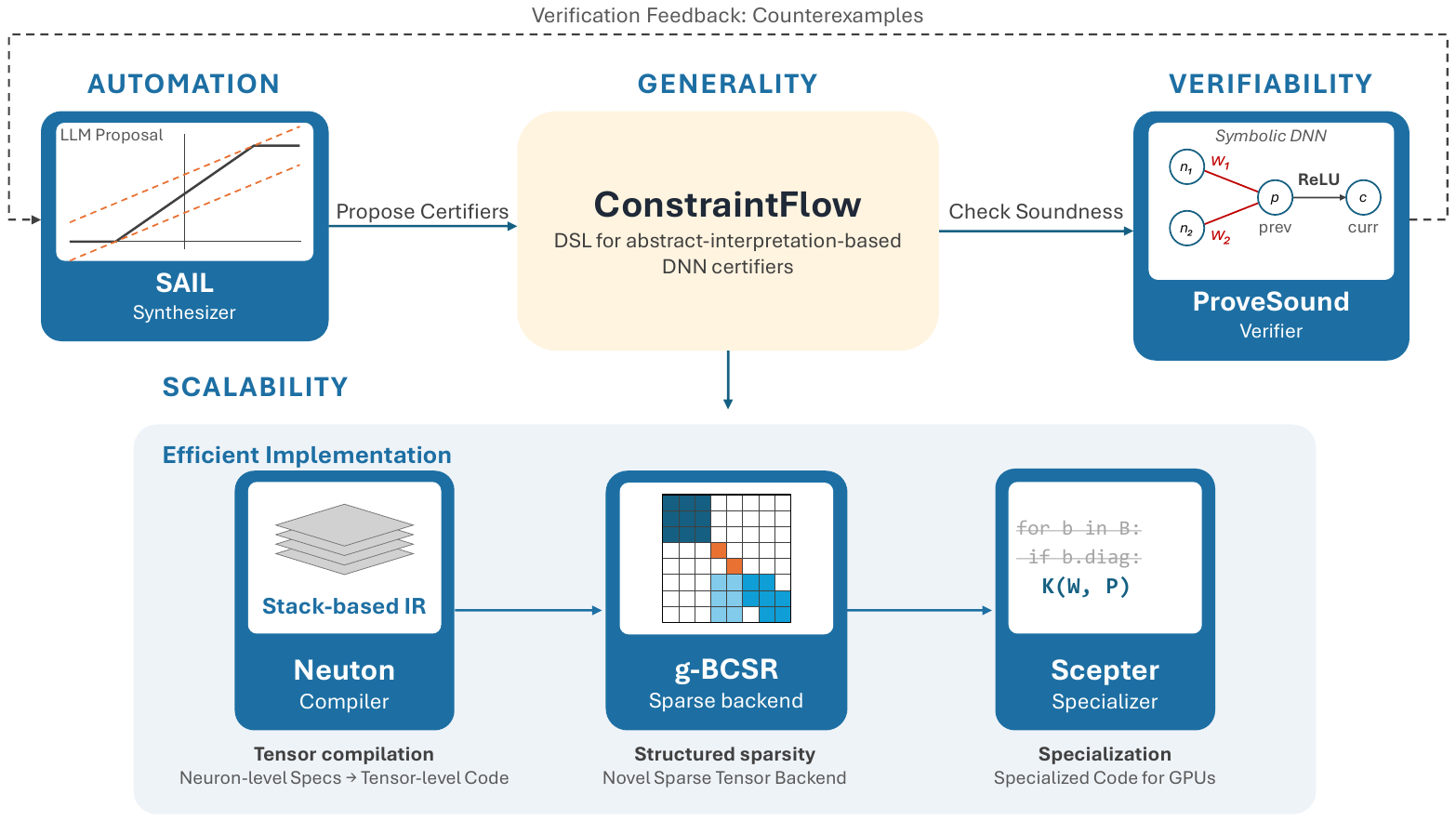}
  \caption{\revision{The ConstraintFlow framework. A common language for
  mathematical specifications connects soundness verification, tensor
  compilation, structured sparsity, architecture specialization, and
  transformer synthesis.}}
  \label{fig:tpsa-pipeline}
  \Description{The ConstraintFlow DSL connects SAIL for certifier
  synthesis and ProveSound for soundness verification. Counterexample
  feedback guides synthesis. Below the DSL, Neuton, g-BCSR, and Scepter
  provide tensor compilation, structured sparsity, and specialized GPU
  execution. The figure groups these capabilities under automation,
  generality, verifiability, and scalability.}
\end{figure*}

\revision{\emph{Scalability} requires executing these certifiers on large
DNNs within practical runtime and memory limits. Libraries such as
auto\_LiRPA, IVAN, and ERAN provide optimized implementations for a fixed
set of abstract domains and transformers~\cite{autolirpa,ivan,eran}.
Adding a new domain, modifying a transformer, or combining certifiers
typically requires writing tensor code from scratch or modifying library
internals. These implementation costs make it difficult to explore new
designs. \emph{Automation} must also support the mathematical design of
the transformers. Even when verification and execution are available,
deriving a precise transformer still requires expertise in abstract
interpretation. Helping users propose and refine transformers can make
certifier development accessible beyond a small group of specialists.}

\revision{\textbf{We address these challenges through a programming
languages approach based on high-level mathematical specifications of
DNN certifiers.} A domain-specific language (DSL) allows users to
specify different abstract domains and transformers without writing
low-level tensor code. Users describe the analysis as operations over
individual neurons and their abstract values, closely matching its
mathematical presentation in the literature. This specification provides
information for several tasks. Its constraints describe the soundness
obligations, and its transformers describe the computation to execute.
The neuron-level operations guide tensor compilation, while their
relationships to the network structure support sparse representations
and architecture-specific execution. The language also defines a space
of candidate transformers that can be proposed and checked. The
mathematical specification therefore provides a common basis for
analysis design, soundness verification, and efficient execution.}

\revision{We present ConstraintFlow, a framework for specifying,
verifying, and efficiently executing DNN certifiers
(Figure~\ref{fig:tpsa-pipeline}). The DSL gives mathematical specifications
a precise meaning through a type system and operational
semantics~\cite{cfpaper}. ProveSound interprets the specifications
symbolically to check transformer soundness~\cite{pspaper}. Neuton
translates their neuron-level computations into tensor
code~\cite{neutonpaper}. g-BCSR provides a structured sparse backend for
this code, and Scepter specializes its execution for a given DNN
architecture. SAIL uses the same language to propose transformers and
the verifier's feedback to refine them~\cite{sailpaper}.}

\section{ConstraintFlow}
\label{sec:tpsa-language}

\paragraph{The ConstraintFlow DSL}
In ConstraintFlow, a DNN certifier is specified in three
steps~\cite{cfpaper}. Users define its abstract domain, its abstract
transformers, and the direction and order in which constraints flow
through the network. These choices follow the natural mathematical
description of an abstract interpreter. The abstract domain describes
the information maintained for each neuron, together with constraints
relating this information to the neuron's concrete value. Transformers
specify how to compute this information for each DNN operation, while
the flow determines how the transformers are applied across the network.
The DSL provides specialized datatypes such as polyhedral expressions,
which represent affine combinations of neurons and allow users to
express common affine constraints directly. A type system and
operational semantics give these specifications a precise meaning.
We specify four existing certifiers and four new designs with different
abstract domains and propagation strategies in just
\textbf{11--67 lines each}~\cite{cfpaper,neutonpaper}.

\paragraph{Soundness Verification.}
The constraints in a ConstraintFlow specification describe what makes
its transformers sound, but establishing that the transformers preserve
these constraints still requires a proof. We develop ProveSound, a
language-based verifier that establishes this property by treating the
specification as the program to be verified~\cite{pspaper}, as shown in
Figure~\ref{fig:tpsa-pipeline}.
Since a DNN is an input to the certifier, the proof must apply across
network architectures, and verifying the specification on one fixed
network is insufficient. This is particularly challenging for certifiers
that use polyhedral bounds, which are affine expressions over neurons.
These expressions may refer to neurons anywhere in
the network, introducing relationships that are unknown before the
certifier executes. We introduce a \emph{symbolic DNN} that represents
the neurons and abstract values needed to execute a transformer,
expanding it as the specification accesses further neurons. The
symbolic semantics overapproximates concrete executions of the
specification and generates SMT queries that check whether a transformer
can violate its specified soundness constraints.

Our verification procedure establishes soundness for \textbf{networks
of arbitrary depth}, subject to bounds on the number of neurons per
layer and terms per expression, and the supported traversal conditions.
The evaluation includes challenging changes to the rules for refining
bounds, new abstract domains, and transformers for additional operations
such as absolute value and HardSigmoid. ProveSound detects \textbf{every
injected unsound mutation} and verifies every tested transformer for an
additional operation in \textbf{under~six~seconds}.

\paragraph{Bridging the Semantic Gap.}
ConstraintFlow lets users describe a certifier mathematically, but
executing this description efficiently requires translating it into
tensor code. Most certifiers, including DeepPoly~\cite{deeppoly} and
DeepZ~\cite{deepz}, naturally describe how to compute a neuron's abstract
value from those of its inputs. Efficient implementations instead
process entire layers using tensor operations, creating a
\emph{neuron-to-tensor semantic gap}. For example, the coefficients of
one affine bound form a vector, while the coefficient vectors for a
layer form a matrix. Translating operations on these bounds requires determining
which dimensions refer to the same neurons and where values must be
replicated or summed.

We develop Neuton, a compiler that derives these tensor computations
automatically from the specification~\cite{neutonpaper}. Its novel shape
analysis over a stack-based intermediate representation tracks the
dimensions introduced by processing neurons together and inserts the
required expansions, broadcasts, and reductions. The intermediate
representation also supports domain-specific rewrite rules that replace
inefficient computation patterns with optimized tensor kernels. For
example, a sequence of broadcasts, multiplication, and summation can
be replaced by matrix multiplication when its dimensions permit.
Neither the tensor operations nor these optimizations need to be
specified by the user.

We prove that, under the formal semantics, terminating generated
programs compute the same abstract values as their neuron-level
specifications.
Neuton compiles all eight certifiers, including \textbf{four unavailable
in ERAN, IVAN, and auto\_LiRPA}~\cite{eran,ivan,autolirpa}, while its
automatic rewrites provide a geometric-mean speedup of \textbf{$2.6\times$}
over unoptimized tensor code, measured on the 183 certifier--network
pairs for which both variants complete execution.

\paragraph{Structured Sparsity.}
The tensors used by DNN certifiers are often sparse because an affine
bound mentions only a subset of the network's neurons, leaving the
coefficients of all other neurons zero. The nonzero coefficients form blocks
associated with layers of different sizes, and the blocks can themselves
have structure such as diagonals or convolutional patterns. Entry-based
sparse formats store individual nonzero coefficients, while conventional
block formats use uniformly sized blocks; neither directly exploits
this combination of structure. We develop g-BCSR~\cite{neutonpaper}, a
sparse backend for Neuton's generated code that stores variable-sized
blocks aligned with layers and chooses compact representations for
the sparsity and repeated values within each block.

We prove that the supported sparse binary operations and multiplication
agree with their dense counterparts. Across completed runs with eight
certifiers and six representative networks, g-BCSR reduces peak memory
by \textbf{$8.6\times$ in geometric mean} relative to the variant without
it. Combined with Neuton's rewrites, it gives generated certifiers CPU
performance comparable to hand-optimized ERAN, IVAN, and auto\_LiRPA
implementations on the evaluated workloads.

\paragraph{Architecture Specialization.}
Although tensor compilation and structured sparse storage provide
efficient CPU implementations, running the generated programs on GPUs
still incurs substantial overhead. Before performing sparse arithmetic,
Python code determines which blocks interact, aligns their indices, and
selects the tensor kernels to launch. This CPU work leaves the GPU
waiting between operations and limits optimization across them, while
some control decisions also require values to be copied from the GPU.
Many decisions depend only on the DNN
architecture and execution configuration, which are known before
certification begins. Scepter uses this information to execute the
structural work in advance and generate a specialized program containing
the tensor computations to run on the GPU. For programs whose
structural schedule can be determined from this information, we prove
that specialization preserves the generated program's results.
Scepter therefore completes the execution path in
Figure~\ref{fig:tpsa-pipeline} without requiring users to write a
separate GPU implementation.

On an A100 GPU, across 38 networks including residual networks with
approximately 967,000 neurons, Scepter achieves a \textbf{$20.1\times$
geometric-mean runtime speedup} over unspecialized programs on the 249
certifier--network pairs that both complete. It also completes
\textbf{16 of the 17 pairs} where the unspecialized programs exhaust memory
or time. Against the state-of-the-art GPU library
auto\_LiRPA~\cite{autolirpa,autolirpalibrary}, geometric-mean speedups are
\textbf{$7.1\times$ for DeepPoly}, $18.0\times$ for IBP, and
$12.9\times$ for CROWN-IBP.

\paragraph{Transformer Synthesis.}
The preceding components verify and execute a supplied transformer, but
deriving its mathematical rules still requires expertise in abstract
interpretation. SAIL uses a language model to propose transformers in
ConstraintFlow and ProveSound to check them~\cite{sailpaper}, forming
the feedback loop in Figure~\ref{fig:tpsa-pipeline}. When a proposed
transformer is unsound, counterexamples identify cases where its
bounds fail to overapproximate the DNN operation, while a cost measuring
unsoundness guides subsequent revisions. Acceptance depends on
verification within its supported scope, so a low cost alone does not
establish soundness.

In the DeepPoly ablation, combined cost and counterexample feedback
produces \textbf{sound transformers for 10 of 14 operators, compared
with 4 without feedback}. These transformers use the same language as
handwritten specifications and can be compiled by Neuton when their
operations are supported, although they have not been evaluated through
the complete~optimized~stack.

\paragraph{A Common Specification.}
ConstraintFlow addresses generality, verifiability, scalability, and
automation through a common mathematical specification. Generality
comes from expressing different abstract domains, transformers, and
propagation strategies in the DSL. ProveSound provides verifiability
by checking that these transformers preserve the specified soundness
constraints within its verification scope. The same description of the
computation drives Neuton's tensor compilation, g-BCSR's sparse
execution, and Scepter's architecture specialization, providing
scalability without requiring users to implement each certifier
separately. SAIL uses the language and ProveSound's feedback to automate
transformer design. This language-based approach lets users develop new
mathematical analyses while reusing the infrastructure for their
verification and efficient execution.